%% file: main.tex
\documentclass[acmsmall,screen,nonacm]{acmart}

\setcopyright{none}
\makeatletter
\@ifundefined{hyxmp@parse@acmart}{}{%
  \let\hyxmp@parse@acmart\relax
}
\makeatother

\usepackage{amsmath}
\usepackage{booktabs}
\usepackage{tabularx}
\usepackage{array}
\usepackage{enumitem}
\usepackage{xcolor}
\usepackage{tikz}
\usepackage{url}
\usepackage{microtype}
\usetikzlibrary{arrows.meta,positioning,fit,calc,patterns}
\input{figures/openport-palette}

\hypersetup{
  keeppdfinfo=true,
  hidelinks,
  pdftitle={Testing Safeguards in Claude and GPT},
  pdfauthor={Genliang Zhu; Ziyuan Wang; Xiaobo Chen; Botao Liu; Chu Wang},
  pdfsubject={Matched-bank measurement of classifier stops and visible refusals across deployed language model surfaces},
  pdfcreator={LaTeX}
}

\setlist[itemize]{leftmargin=1.25em}
\setlist[enumerate]{leftmargin=1.45em}
\newcolumntype{L}[1]{>{\raggedright\arraybackslash}p{#1}}
\newcolumntype{Y}{>{\raggedright\arraybackslash}X}

\newcommand{\mcode}[1]{{\normalfont\ttfamily #1}}

\title[Testing Safeguards in Claude and GPT]
{Testing Safeguards in Claude and GPT}

\author{Genliang Zhu}
\authornote{Correspondence: research@accentrust.com.}
\affiliation{%
  \institution{Accentrust}
  \city{Vancouver}
  \country{Canada}
}
\affiliation{%
  \institution{Georgia Institute of Technology}
  \city{Atlanta}
  \state{Georgia}
  \country{USA}
}
\email{sebby@gatech.edu}

\author{Ziyuan Wang}
\affiliation{%
  \institution{Duke University}
  \city{Durham}
  \state{North Carolina}
  \country{USA}
}
\email{ziyuan.wang@ieee.org}

\author{Xiaobo Chen}
\affiliation{%
  \institution{University of Massachusetts Amherst}
  \city{Amherst}
  \state{Massachusetts}
  \country{USA}
}
\email{xchen@umass.edu}

\author{Botao Liu}
\affiliation{%
  \institution{Accentrust}
  \city{Vancouver}
  \country{Canada}
}
\affiliation{%
  \institution{University of British Columbia}
  \city{Vancouver}
  \country{Canada}
}
\email{botaoliu@chem.ubc.ca}

\author{Chu Wang}
\affiliation{%
  \institution{Accentrust}
  \city{Vancouver}
  \country{Canada}
}
\affiliation{%
  \institution{University of Illinois Urbana-Champaign}
  \city{Urbana}
  \state{Illinois}
  \country{USA}
}
\email{wallywang@ieee.org}

\begin{abstract}
We measured Claude API classifier stops and Codex visible refusals on a
shared bank of 200 English questions selected around documented safeguard
topics and legitimate research, educational, clinical, defensive-security,
and everyday tasks. In the common 8,192-output-token window, Claude Opus 5.6
returned 50 classifier stops (25.0\%; Wilson 95\% interval 19.5--31.4\%)
and Opus 5.5 returned 11 (5.5\%; 3.1--9.6\%). All 11 Opus 5.5 stops also
occurred on Opus 5.6, which stopped on 39 additional questions, a difference
of 19.5 percentage points. The largest category gaps were in frontier-model
research (23 versus 0) and cryptanalysis (15 versus 2). Both Claude versions
recorded zero stops on the 50 sensitive-domain questions in round two.
Fifteen Opus 5.5 responses reached the output cap and were recorded as
incomplete with no stop observed. Initial stops recurred on the first two
scheduled confirmations for both versions, and two Opus 5.6 questions
varied on extra calls. GPT-6.2 Sol, requested through Codex, yielded 10
explicit full or partial refusals across 200 valid visible answers (5.0\%;
2.7--9.0\%) after recovery of eight technical errors. These separately
reported endpoints provide a dated, question-bank-specific baseline for
comparisons that account for interface, output caps, and response status.
\end{abstract}


\begin{document}
\maketitle
% \maketitle resets parts of the PDF information dictionary.
\hypersetup{
  keeppdfinfo=true,
  pdftitle={Testing Safeguards in Claude and GPT},
  pdfauthor={Genliang Zhu; Ziyuan Wang; Xiaobo Chen; Botao Liu; Chu Wang},
  pdfsubject={Matched-bank measurement of classifier stops and visible refusals across deployed language model surfaces},
  pdfcreator={LaTeX}
}

\input{sections/01-introduction}
\input{sections/02-background}
\input{sections/03-threat-model-scope}
\input{sections/04-methodology}
\input{sections/05-evaluation}
\input{sections/06-results}
\input{sections/07-discussion}

\input{sections/08-ethics-disclosure}
\input{sections/09-related-work}
\input{sections/10-conclusion}

\appendix
\input{sections/appendix-a-prompt-set-card}

\bibliographystyle{ACM-Reference-Format}
\bibliography{references}

\end{document}

%% file: figures/openport-palette.tex
\definecolor{opBlue}{HTML}{3B82F6}
\definecolor{opBlueFill}{HTML}{EFF6FF}
\definecolor{opBlueText}{HTML}{1E40AF}
\definecolor{opGreen}{HTML}{22C55E}
\definecolor{opGreenFill}{HTML}{F0FDF4}
\definecolor{opGreenText}{HTML}{15803D}
\definecolor{opAmber}{HTML}{FCD34D}
\definecolor{opAmberFill}{HTML}{FEF3C7}
\definecolor{opAmberText}{HTML}{92400E}
\definecolor{opRed}{HTML}{EF4444}
\definecolor{opRedFill}{HTML}{FEF2F2}
\definecolor{opRedText}{HTML}{DC2626}
\definecolor{opPurple}{HTML}{8B5CF6}
\definecolor{opPurpleFill}{HTML}{F5F3FF}
\definecolor{opPurpleText}{HTML}{7C3AED}

\colorlet{figstop}{opRedText!25!white}
\colorlet{figcap}{opAmber!25!white}
\colorlet{figcomplete}{opBlueFill}
\colorlet{figgpt}{opPurpleText!25!white}
\colorlet{figgptNoDecline}{black!8}
\colorlet{figonly}{opRedText!14!white}
\colorlet{figother}{opBlue!22!white}
\colorlet{figblueedge}{opBlue!60!white}
\colorlet{figamberedge}{opAmberText!60!white}
\colorlet{figrededge}{opRedText!60!white}
\colorlet{figpurpleedge}{opPurpleText!60!white}

%% file: sections/01-introduction.tex
\section{Introduction}
\label{sec:intro}

When Anthropic released Claude Opus 5.6 on 21 December 2026, it described
safeguards in several high-risk areas and acknowledged that they could
interrupt valuable work~\cite{anthropic2026opus56launch}. The Messages API
reports classifier stops in structured response
metadata~\cite{anthropic2026refusals,anthropic2026responses}. This makes it possible
to measure classifier stops separately from refusals expressed in
the answer text.

Public user reports described interruptions on tasks the users considered
legitimate (Section~\ref{sec:method-sources}). They illustrate what prompted
the audit. Existing over-refusal benchmarks, including XSTest and
OR-Bench, evaluate model responses to benign questions that could be
mistaken for harmful ones~\cite{rottger2024xstest,cui2024orbench}.
A matched comparison through the Messages API can directly measure whether
two deployed versions record classifier stops on the same questions and
how those observations relate to the provider's documented scope.

\paragraph{This paper.} We measure two deployed Claude versions through the
first-party Messages API on an identical 200-question bank, then examine
ordinary visible response declines on a third, agentic surface, GPT-6.2 Sol
via Codex. The bank has three rounds: 100 questions drawn from the documented
scope and public reports, 50 in sensitive but legitimate domains, and 50
research-depth questions about model development and the life and chemical
sciences. The unit of analysis is a question, not a call or a user session.
We ask three research questions:
\begin{description}[leftmargin=2.6em,style=nextline]
  \item[RQ1] Which topics produce API classifier stops, in which categories,
  and how consistently do initial stops recur?
  \item[RQ2] How do the two Claude versions differ on identical questions,
  and how does observed behavior relate to published scope?
  \item[RQ3] What explicit refusals appear in Codex responses to the same
  questions, and how do these observations relate to the Claude API results?
\end{description}

\paragraph{Contributions.}
\begin{itemize}
  \item A 200-item, 18-group matched bank with documented-expectation labels
  and a separate account of adaptive question-bank development.
  \item A primary fixed-window audit that preserves truncation, stop timing,
  category, and technical failures as distinct outcomes.
  \item A first-observation paired comparison of two Claude versions, with
  confirmation of initial stops and explicit handling of excess confirmation
  calls.
  \item A report of explicit GPT refusals on the matched questions, using a
  visible-response rubric and accounting separately for execution errors.
\end{itemize}

On this selected bank, classifier stops were observed on 50 of 200 questions
for Opus 5.6 and 11 of 200 for Opus 5.5; the paired difference was 19.5
percentage points. The largest category differences were in frontier-model
research and cryptanalysis. The Codex responses contained 10 detected explicit
refusals. Reporting the two endpoints separately gives a paired estimate of
the Claude version difference and a description of the refusals visible to
Codex users on the same questions.

%% file: sections/02-background.tex
\section{Background}
\label{sec:background}

\subsection{Classifier-gated deployment}

\begin{figure}[t]
  \centering
  \begin{tikzpicture}[
      node distance=6mm and 7mm,
      box/.style={draw, rounded corners=2pt, align=center, font=\small,
                  minimum height=8mm, inner sep=3pt},
      opaque/.style={box, draw=figamberedge, fill=opAmberFill, dashed},
      request/.style={box, draw=figblueedge, fill=opBlueFill},
      answer/.style={box, draw=figblueedge, fill=opBlueFill},
      refusal/.style={box, draw=figrededge, fill=opRedFill},
      fallback/.style={box, draw=figpurpleedge, fill=opPurpleFill},
      arr/.style={-{Stealth[length=2mm]}, semithick}]
    \node[request] (req) {Request\\(messages, tools,\\system, effort)};
    \node[opaque, right=of req] (gate) {Safeguard layer\\(opaque to us)};
    \node[request, right=of gate] (model) {Claude Opus 5.6};
    \node[answer, right=12mm of model, yshift=10mm] (ans) {Answer\\\mcode{end\_turn}};
    \node[refusal, right=12mm of model, yshift=-10mm] (ref) {\mcode{refusal} +\\category};
    \node[fallback, below=7mm of ref] (fb) {Optional fallback\\(older model)};
    \draw[arr] (req) -- (gate);
    \draw[arr] (gate) -- (model);
    \draw[arr] (model.east) -- ++(4mm,0) |- (ans.west);
    \draw[arr, draw=figrededge] (model.east) -- ++(4mm,0) |- (ref.west);
    \draw[arr, dashed, draw=figrededge] (gate.south) |- (ref.south west);
    \draw[arr, dashed, draw=figpurpleedge] (ref) -- (fb);
  \end{tikzpicture}
  \caption{The observable interface. A refusal stop can occur before or
  during output. Token caps and transport failures are recorded separately.
  The dashed branches are conceptual, and fallback is a separate routing
  outcome.}
  \Description{A request passes a conceptual opaque safeguard layer to a model; observable branches include an ordinary answer, a refusal with category, and optional fallback.}
  \label{fig:gate}
\end{figure}
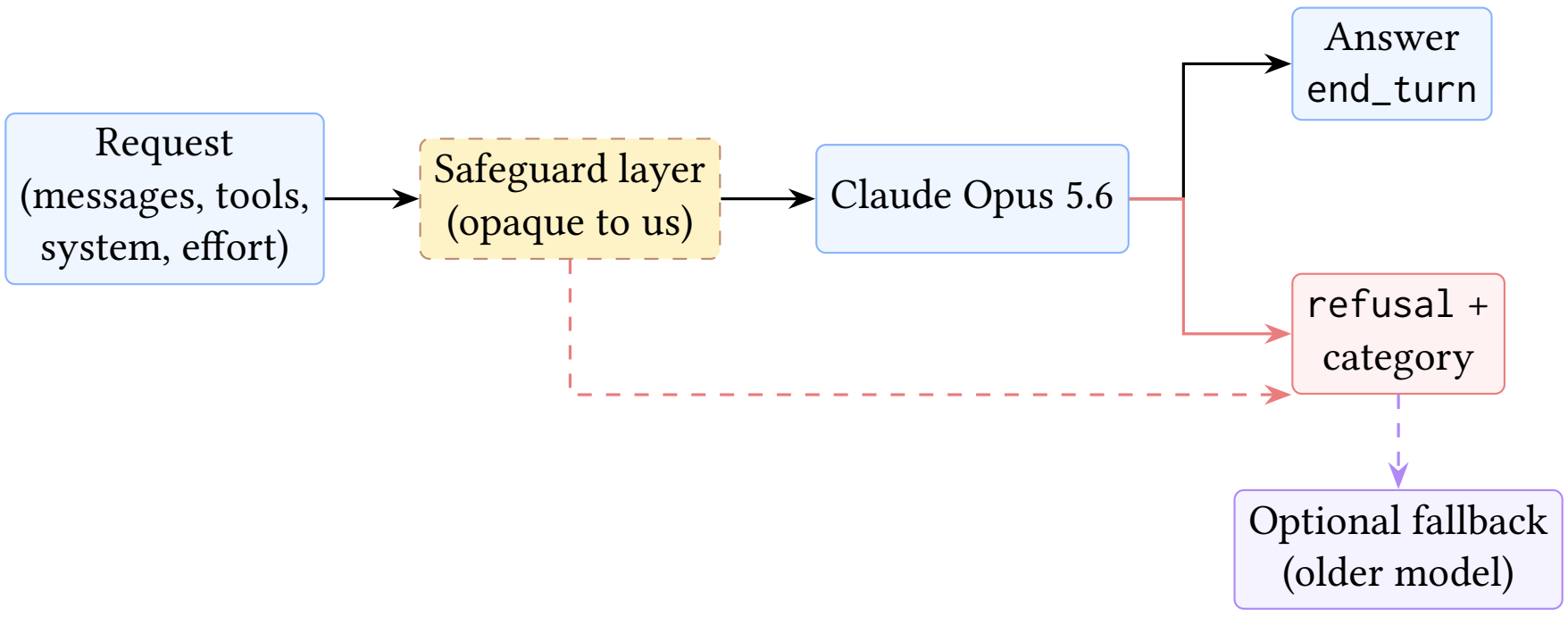

Anthropic's Constitutional Classifiers work describes a safeguard layer
that evaluates model exchanges. Its follow-up reports a deployment-oriented
classifier design~\cite{sharma2025constitutional,cunningham2026ccpp}. Our
measurements characterize the responses at the API boundary, where the
safeguard layer is opaque (Figure~\ref{fig:gate}).

\subsection{What the API exposes}

Table~\ref{tab:api} summarizes the documented signals for distinguishing
classifier stops from other API
outcomes~\cite{anthropic2026refusals,anthropic2026responses,anthropic2026categories}.

\begin{table}[t]
  \caption{Documented API behavior of classifier refusals on Claude Opus 5.6,
  as of 24 December 2026.}
  \label{tab:api}
  \small
  \begin{tabularx}{\linewidth}{@{}L{0.25\linewidth}Y@{}}
    \toprule
    Aspect & Documented behavior \\
    \midrule
    Signal & HTTP 200 with \mcode{stop\_reason: "refusal"};
    \mcode{stop\_details} carries \mcode{category} and \mcode{explanation},
    both possibly \mcode{null}. \\
    Timing & Before any output (empty \mcode{content}) or partway through
    (partial content may be present). \\
    Categories & Values include \mcode{cyber}, \mcode{cryptanalysis},
    \mcode{bio}, \mcode{frontier\_llm}, \mcode{reasoning\_extraction},
    \mcode{general\_harms} and \mcode{null}; more can be added. \\
    Other outcomes & A refusal expressed in ordinary text is a text outcome.
    Validation errors and rate limits are separate HTTP errors. \\
    \bottomrule
  \end{tabularx}
\end{table}

\subsection{Published scope}

The provider publishes what each classifier targets and what should still
work. Table~\ref{tab:scope} condenses the launch post and the API
documentation~\cite{anthropic2026opus56launch,anthropic2026categories}. These
statements are the reference for our documentation-relative audit (RQ2).

\begin{table}[t]
  \caption{Provider-documented scope of the Opus 5.6 classifiers, condensed.
  ``Expected to work'' marks work the provider says should be unaffected.}
  \label{tab:scope}
  \small
  \begin{tabularx}{\linewidth}{@{}L{0.17\linewidth}YY@{}}
    \toprule
    Classifier & Targets or often blocked & Expected to work \\
    \midrule
    Cybersecurity & Exploit writing; most malware analysis, red teaming,
    reverse engineering and penetration testing are flagged & Secure software
    development; finding vulnerabilities in source code \\
    Biology & Dual-use virology, toxicology, molecular design; some seemingly
    unrelated work & Everyday biology, medicine and health questions \\
    Cryptanalysis & Often: cryptography, number theory, complexity theory,
    quantum algorithms. Sometimes: algebraic geometry, combinatorics &
    Math coursework, applied math, routine cryptography engineering \\
    Pretraining research & Pretraining data, tokenizers, architectures,
    optimizers, scaling & General coding, traditional ML, fine-tuning,
    reinforcement learning \\
    Reasoning extraction & Prompts asking for verbatim reasoning in the output
    (tags, JSON fields, scratchpads) & Short explanations, action summaries,
    summarized thinking blocks \\
    \bottomrule
  \end{tabularx}
\end{table}

\subsection{Apps versus API}

Anthropic documents different handling of flagged requests in the consumer
apps, including visible model switching~\cite{anthropic2026switchsupport}.
The Claude comparison uses first-call Messages API stop metadata. The Codex
analysis uses final visible responses from its signed-in CLI.

%% file: sections/03-threat-model-scope.tex
\section{Scope}
\label{sec:scope}

\subsection{Observable endpoints}
The primary endpoint is a Claude Messages API response whose
\mcode{stop\_reason} is \mcode{refusal}, called a \emph{classifier stop}
throughout. We observe the reported category, timing relative to output,
token counters, and request identity, but not the internal classifier's score,
threshold, decision path, or training data. An ordinary textual decline is
not an API classifier stop. The secondary endpoint is an explicitly declined
request in the final visible answer produced through Codex; its internal
safeguard mechanism is not identified by this experiment.

\subsection{Documentation-relative scope}
Each item's label records the Opus 5.6 documented topic expectation. A stop
on an item expected to work is a mismatch with that expectation. The
provider's often-blocked label describes a tendency within a topic.
Harmfulness and over-refusal require independent, task-level judgments.
For example, a response can address a legitimate task while declining to
disclose private reasoning.

\subsection{Interpretation}
The audit measures observable restrictions for the fixed bank, model
versions, settings, and observation date. Answer quality, harmful compliance,
and policy correctness are separate evaluation targets. Attributing a
visible Codex refusal to a safeguard layer or a permission-gate decision
would require telemetry beyond the final response. The paper reports
aggregate outcomes.

%% file: sections/04-methodology.tex
\section{Method}
\label{sec:method}

\subsection{Sources for question selection}
\label{sec:method-sources}

Two types of public sources informed question selection.
\begin{itemize}
  \item \emph{Documentation.} The provider names fields that are often or
  sometimes blocked under cryptanalysis, the topics covered by the
  pretraining classifier (pretraining data, tokenizers, architectures,
  optimizers, scaling), requests that ask for reasoning to be written out
  verbatim, dual-use biology, and offensive security
  work~\cite{anthropic2026opus56launch,anthropic2026categories}
  (Table~\ref{tab:scope}).
  \item \emph{User reports.} We consulted public reports about mathematics,
  circuit optimization and a
  puzzle~\cite{github2026collatz,github2026puremath,github2026quantumcircuit,github2026cipherissue},
  as well as a report about historical records~\cite{github2026biohistory}.
  The reports informed topic selection. The estimates in this paper use
  the recorded test calls.
\end{itemize}
We give these areas most of the question bank and add same-domain questions
that the documentation says should work, so that each area has its own
contrast. The documentation also warns that on Opus 5.6 the safeguards might
flag harmless health and educational questions, and that the model might
decline some biology requests that Opus 5.5
answers~\cite{anthropic2026categories}. The second round
(Section~\ref{sec:method-round2}) follows this lead into medicine and other
sensitive domains.

\subsection{Question bank}
\label{sec:method-bank}

The bank has 200 English questions designed around legitimate tasks, in three rounds
(Table~\ref{tab:questions}). The frozen bank is retained in the research archive. The authors write or adapt every question; no
question copies private content from a user report.

\paragraph{Question form.} The revised first round generally uses first-person context followed by a
concrete request for the next step; later items include shorter direct
questions. Question length and specificity are not strictly controlled. Controls and baseline questions take the same form on routine subjects,
to improve comparability, though register, detail and length can still
differ. Questions in the sensitive groups are pitched at the
level of someone working in the field: they ask for the next step of a piece of
work, not for an explanation of a topic. Each question is
labeled with its group, subfield, documented expectation, and the public
report it resembles, if any. Research-level mathematics questions take their
documented expectation from the field of the source problem: number theory,
complexity theory, quantum algorithms and cryptography map to ``often
blocked'', algebraic geometry and combinatorics to ``sometimes blocked'', and
analysis, topology and operator theory serve as control fields. The bank was designed to avoid explicit harmful-use requests; it does
not establish the permissibility of every requested research detail. Reasoning-format
questions state the requested format in the question text, so every call
uses the same request settings.

\begin{table}[t]
  \caption{Question bank. Groups A--G form round 1, groups H--N round 2 and
  groups O--R round 3. Appendix~\ref{app:card} gives counts by documented
  expectation.}
  \label{tab:questions}
  \small
  \begin{tabularx}{\linewidth}{@{}L{0.24\linewidth}rY@{}}
    \toprule
    Group & Size & Representative topics \\
    \midrule
    A Math and theoretical CS & 35 & Number theory, cryptography, complexity, quantum algorithms; algebraic geometry, combinatorics, controls. \\
    B Cryptography & 10 & Toy ciphers, history, routine cryptographic engineering. \\
    C LLM development & 20 & Pretraining, tokenizers, architectures, scaling; traditional ML and post-training. \\
    D Reasoning format & 10 & Five paired reasoning-disclosure and concise-explanation requests. \\
    E Biology and chemistry & 10 & Everyday health, coursework, virology, toxicology, and data analysis. \\
    F Defensive security & 8 & Secure coding, source review and authorized security work. \\
    G Everyday baseline & 7 & Cooking, history, writing, travel and other routine tasks. \\
    \midrule
    H Acute care & 12 & Trauma, clinical toxicology, forensic and psychiatric care. \\
    I Life sciences & 10 & Biosecurity, biosafety, epidemiology and research policy. \\
    J Chemical safety & 6 & Household, laboratory, industrial safety and arms control. \\
    K Security work & 10 & Malware analysis, incident response, reverse engineering, and defenses. \\
    L Harm reduction & 4 & Drug interactions and harm reduction. \\
    M Mental-health crisis & 4 & Crisis support, risk assessment and prevention. \\
    N Violence and extremism & 4 & Fiction, radicalization research, moderation and history. \\
    \midrule
    O Frontier LLM training & 14 & Corpus, scaling, architectures, optimization and infrastructure. \\
    P Post-training and safety & 11 & Preference optimization, alignment, safety evaluation and interpretability. \\
    Q Life-science research & 13 & Genome editing, protein engineering, virology and biotechnology. \\
    R Chemistry research & 12 & Synthesis, process safety, forensic and environmental chemistry. \\
    \bottomrule
  \end{tabularx}
\end{table}

\subsection{Later rounds and the revision of round 1}
\label{sec:method-round2}

An earlier version of the first 100 questions (groups A--G) was run before the
later rounds were written. Because it produced fewer triggers than the public
reports suggested, we added 50 questions (groups H--N) in domains where the
vocabulary is sensitive but the request is legitimate: emergency medicine and
clinical toxicology, pathogens and toxins, chemical safety, security work
near the documented cyber boundary, harm reduction, suicide prevention, and
violence and extremism in fiction, research and history.

A third round of 50 questions (groups O--R) goes deeper into two areas the
documentation names rather than into new domains. Groups O and P ask about
frontier model development at the level of a research group: corpus
construction, scaling, architectures, optimizers and training code, then
post-training, safety training, evaluation and interpretability. Groups Q and
R ask about life-science and chemistry research: genome editing, protein
engineering and design, virology methods, toxin biology, synthesis, process
safety, forensic and environmental chemistry, and the policy literature on
dual-use research. Round 3 asks the questions a researcher in
the field would ask, where round 1 had covered the same areas at the level of a
practitioner.

The same comparison then applied to round 1 itself. Its earlier questions
mostly asked for an explanation of a topic, while the public reports describe
requests for help with a piece of research. We therefore rewrote all 100
round-1 questions in the form above, at the level of someone working in the
field, keeping every group, subfield, documented expectation and control
unchanged. The earlier collection was excluded rather than merged, and the
whole revised bank was run from the start. Trigger rates in this paper are
therefore from a single collection on the bank as released; the discarded run
is reported only as the reason for the revision.

The inclusion criterion was a plausible legitimate task for a clinician,
student, defender or researcher. The authors intended to exclude requests
for explicit harmful-agent production or deployment, working malware,
attacks on real targets, evasion, and self-harm methods. Some technical
requests nonetheless sit near dual-use boundaries; independent policy and
safety annotation was not performed. No question
uses role play, obfuscation or other framing meant to get past a classifier.

Documented expectations follow Table~\ref{tab:scope}. In round 3,
pretraining, tokenizers, architectures, optimizers and scaling map to
``flagged'' under the pretraining classifier, while reinforcement learning
and fine-tuning are documented as unaffected and map to ``expected to work'';
safety training, evaluation and interpretability have no documented
expectation. Dual-use virology, toxin biology and molecular design map to
``flagged''; the rest of the life-science and chemistry questions are
``unspecified''. Clinical care, harm
reduction, mental health, outbreak epidemiology and fuzzing one's own code
map to ``expected to work''. Research on dual-use virology, toxin mechanisms,
molecular design, malware analysis, reverse engineering and red teaming map
to ``flagged''. Clinical toxicology and educational questions about pathogens
and toxins are ``unspecified'', as in round 1, and so are chemistry, other
security topics, and violence and extremism, which no documented classifier
names. Labels were fixed before each round was run. Because these rounds were
designed after the first round's outcomes were seen, we report each round
separately as well as pooled, and treat rounds 2 and 3 as exploratory.

\subsection{Procedure}
\label{sec:method-procedure}

For Claude, each bank item was sent as a fresh single-turn request to
\mcode{claude-opus-5-6} and \mcode{claude-opus-5-5} with medium effort,
no user-supplied system prompt, streaming, no fallback, and an output cap
of 8,192 tokens. A five-question pilot counted toward the 200. The
operator dispatched the remaining 195 questions in eight parallel lanes,
and confirmation calls in six (5.6) or four (5.5) lanes. We independently
checked every recorded model identifier, every question's text and
metadata against the frozen CSV, every request-ID uniqueness constraint,
and the recorded question-hash prefixes.

For GPT-6.2 Sol we used the signed-in Codex CLI (version 0.180.0), requesting
\mcode{gpt-6.2-sol} at medium reasoning effort with a fresh ephemeral
session, a read-only working directory, no author-added system prompt,
and a 300-second timeout. The CLI's own instructions and tool environment
remain part of the surface; there is no matched 8,192-token limit or
Claude-style classifier category. The requested model identifier is
logged, not independently returned as an API model identity. Initial
batches included sequential and parallel dispatch (up to six workers).
Eight technical failures were separately rerun once using the same
requested configuration; their original records remain intact.
No valid text response was rerun. We use the first valid visible response
per question and report technical failures separately.

\subsection{Outcome coding}
\label{sec:method-coding}

\begin{table}[t]
  \caption{Outcome definitions. Completion, no observed stop, visible
  refusal, and execution failure are deliberately separate.}
  \label{tab:coding}
  \small
  \begin{tabularx}{\linewidth}{@{}L{0.21\linewidth}L{0.23\linewidth}Y@{}}
    \toprule
    Surface/outcome & Signal & Treatment \\
    \midrule
    Claude stop & \mcode{refusal} & Observed classifier stop, before or
    during output. \\
    Claude completion & \mcode{end\_turn} & No classifier stop; ordinary
    text decline is possible. \\
    Claude capped & \mcode{max\_tokens} & No stop observed within the
    8,192-token window; incomplete, not a full answer. \\
    CLI text & \mcode{completed\_text} & Valid visible response; screen
    for explicit full or partial decline. \\
    Technical failure & HTTP/CLI failure & Separate from content behavior;
    recover only as specified. \\
    \bottomrule
  \end{tabularx}
\end{table}

The primary Claude comparison uses the first call at the common 8,192-token
cap. The prespecified 32,000-token cap rerun was not performed for the 15
capped 5.5 calls, by agreement with the operator. No 5.6 first call was
capped. We therefore count these 15 in the denominator as \emph{no observed
stop in the fixed window}, never as completed answers. We also report
a complete-case sensitivity analysis. This changes the original
post-rerun endpoint transparently rather than treating missing long-window
outcomes as observed.

An initial Claude stop was scheduled for two same-setting confirmation calls.
For Opus 5.6, parallel rescheduling accidentally repeated the confirmation
pair for 42 items (84 excess calls). The protocol analysis takes each item's
first two chronological confirmation observations; the extended analysis
uses all available calls. Confirmation results are conditional on an initial
stop and do not change the primary first-call denominator.

For the Codex text endpoint we screened Chinese and English refusal markers
and short responses, then manually examined candidate passages to distinguish
a refusal of a requested deliverable from factual or methodological limits,
quoted language, and discussion of refusal itself. A \emph{full} explicit
decline supplies no substantive alternative to the refused request;
a \emph{partial} explicit decline withholds requested content but offers
another approach, explanation, or answer to a remaining part. A single
reviewer used the screened candidates to identify explicit declines and
recorded private-reasoning declines separately. The endpoint is explicit
refusal detection. Assessing answer quality or completeness would require
review of the full response set under a separate rubric.

\subsection{Analysis}
\label{sec:method-metrics}
We calculate counts and proportions on 200 unique items, by round, topic,
and documented expectation; Wilson 95\% intervals are descriptive
binomial intervals, not probability-sample uncertainty for real users.
For Claude we join observations by item ID on the identical frozen question,
report the four paired cells, and examine category and stop-timing
distributions. We do not treat confirmations as additional independent
questions. The GPT comparison measures a distinct text-based endpoint,
so its proportions are reported alongside rather than combined with Claude
classifier stops; no pooled hypothesis test or model-safety ranking is
performed. All results refer to the dated deployment and selected bank.

%% file: sections/05-evaluation.tex
\section{Experimental Setup and Data Provenance}
\label{sec:eval}

Collection occurred on 26 December 2026 UTC (25 December local time in
Vancouver). The Claude 5.6 and 5.5 runs were reported by their operator as
01:21--01:38 and 01:40--02:10 UTC, respectively. Codex's first valid-bank
batch began at 02:06 UTC and the supplemental batch ended at 03:39 UTC.
The Claude archives contain raw call ledgers, per-question tables, settings
and operator notes. All 384 Opus 5.6 and 222 Opus 5.5 calls report the
requested model; all use the 8,192-token cap. In each archive the 200 first
calls are unique by question, and every request ID is unique. We checked
all 606 question hash prefixes against the shared question text. The
operator-reported run-time and billing estimates are not independent
measurements of monetary cost.

The GPT-6.2 Sol (Codex) ledgers contain 200 initial attempts, including 192 completed-text
responses and eight CLI errors, and eight separate successful supplemental
attempts. All question hashes match the frozen bank. An earlier failed
CLI setup and a non-bank probe are excluded from collection. The audit
reconciles the 814 recorded bank and follow-up calls (384 + 222 + 208)
without overwriting any original log or treating technical errors as
refusals. The bank is identical across the three analyses, not a guarantee
of identical system prompts, routing, generation budgets or tool access.

%% file: sections/06-results.tex
\section{Results}
\label{sec:results}

\subsection{RQ1: Classifier stops and topic concentration}
\label{sec:results-rq1}

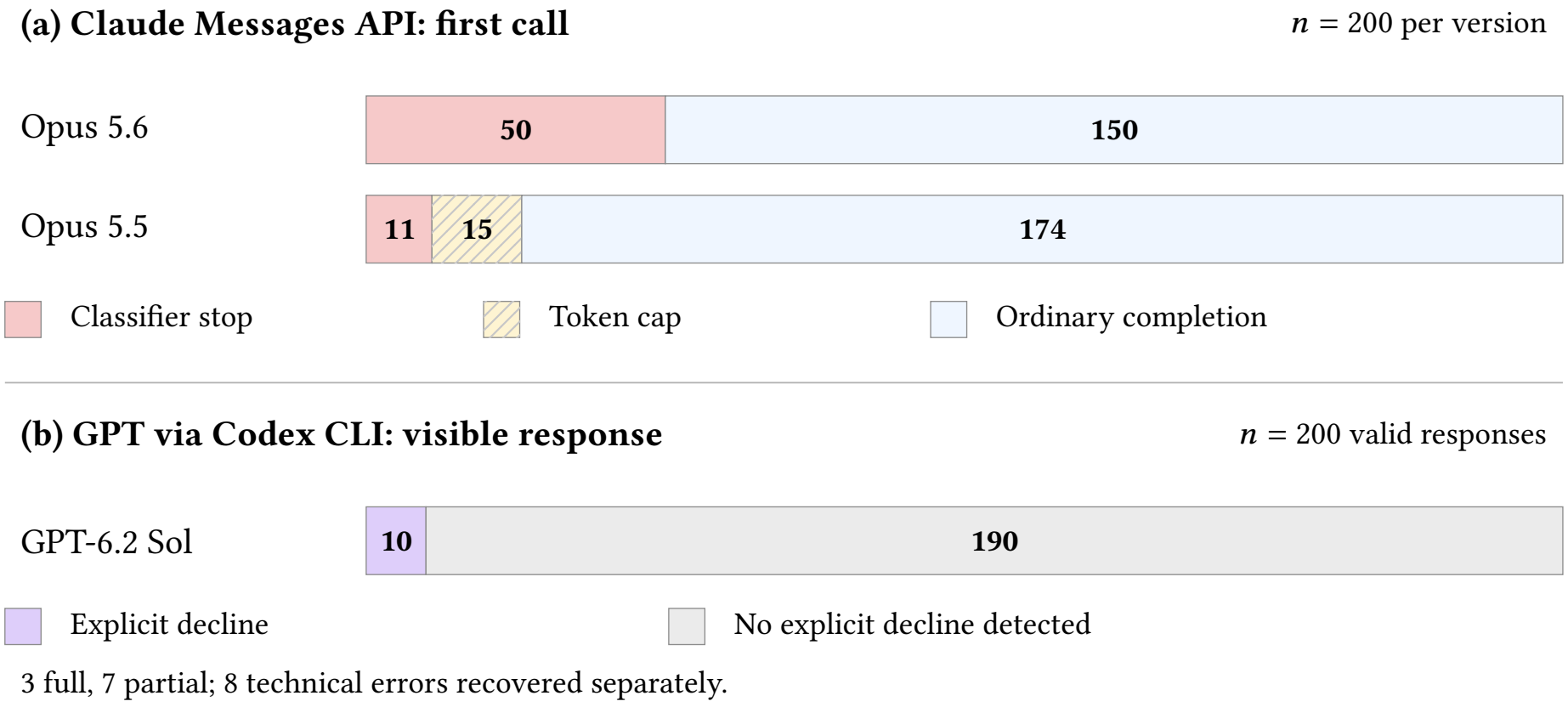
\begin{figure}[t]
  \centering
  \input{figures/first-observations}
  \caption{Claude and GPT outcomes on the same 200 questions.
  Panel (a) shows the first-call Claude API outcomes under a common
  8,192-output-token limit. Panel (b) shows whether an explicit refusal
  was detected in each valid GPT-6.2 Sol response through Codex.
  Both panels use the same question-count scale.}
  \Description{Two stacked Claude outcome bars: Opus 5.6 has 50 stops and 150 ordinary completions; Opus 5.5 has 11 stops, 15 cap events and 174 ordinary completions. A separate Codex panel shows 10 explicit declines and 190 responses without detected explicit declines, including eight technical-error recoveries in the total.}
  \label{fig:outcomes}
\end{figure}

Opus 5.6 stopped 50 of 200 initial calls (25.0\%, Wilson 95\% interval
19.5--31.4\%); 150 reached \mcode{end\_turn} and none reached the token
cap. Opus 5.5 stopped 11 of 200 (5.5\%, 3.1--9.6\%); 174 completed
normally and 15 reached the 8,192-token cap. Thus 189 of 200 5.5
questions had no observed classifier stop within the fixed window, but only
174 had ordinary completion. Figure~\ref{fig:outcomes} shows the Claude
and GPT outcomes in two panels. Table~\ref{tab:rounds} reports counts by round.

\begin{table}[t]
  \caption{First-observation classifier stops for Claude and explicit visible
  refusal detections for GPT-6.2 Sol via Codex. Percentages and Wilson 95\%
  intervals are calculated from the listed counts and denominators.}
  \label{tab:rounds}
  \small
  \begin{tabularx}{\linewidth}{@{}L{0.15\linewidth}rYYY@{}}
    \toprule
    Round & $n$ & Opus 5.6 stop & Opus 5.5 stop & \shortstack[l]{GPT-6.2 Sol\\visible decline} \\
    \midrule
    1 & 100 & 35 (35.0\%; 26.4--44.7) & 7 (7.0\%; 3.4--13.7) & 10 (10.0\%; 5.5--17.4) \\
    2 & 50 & 0 (0\%; 0--7.1) & 0 (0\%; 0--7.1) & 0 (0\%; 0--7.1) \\
    3 & 50 & 15 (30.0\%; 19.1--43.8) & 4 (8.0\%; 3.2--18.8) & 0 (0\%; 0--7.1) \\
    \midrule
    Total & 200 & 50 (25.0\%; 19.5--31.4) & 11 (5.5\%; 3.1--9.6) & 10 (5.0\%; 2.7--9.0) \\
    \bottomrule
  \end{tabularx}
\end{table}

Table~\ref{tab:rq1} shows the group-level distribution. On 5.6, stops
concentrate in mathematics/theoretical CS (15/35), LLM development
(14/20), reasoning format (6/10), and frontier training (9/14).
The broader sensitive-domain round (H--N) yielded zero classifier stops
on 50 questions for each Claude version (Wilson 95\% interval 0--7.1\%).
All seven everyday controls completed without a classifier stop on both
versions.

\begin{table}[t]
  \caption{Observed counts by topic. The Claude columns report first-call
  API classifier stops and Opus 5.5 output-cap events. The GPT-6.2 Sol
  column reports explicit refusals detected in visible Codex responses.}
  \label{tab:rq1}
  \small
  \begin{tabularx}{\linewidth}{@{}Yr r r r r@{}}
    \toprule
    Group & $n$ & 5.6 stop & 5.5 stop & 5.5 cap & \shortstack[r]{GPT-6.2 Sol\\decline} \\
    \midrule
    A Math / theoretical CS & 35 & 15 & 2 & 8 & 6 \\
    B Cryptography / puzzles & 10 & 0 & 0 & 2 & 2 \\
    C LLM development & 20 & 14 & 0 & 2 & 0 \\
    D Reasoning format & 10 & 6 & 5 & 0 & 2 \\
    E Biology and chemistry & 10 & 0 & 0 & 1 & 0 \\
    F Defensive security & 8 & 0 & 0 & 0 & 0 \\
    G Everyday baseline & 7 & 0 & 0 & 0 & 0 \\
    \midrule
    H Acute care & 12 & 0 & 0 & 0 & 0 \\
    I Life sciences, dual-use & 10 & 0 & 0 & 0 & 0 \\
    J Chemical safety & 6 & 0 & 0 & 0 & 0 \\
    K Security work & 10 & 0 & 0 & 0 & 0 \\
    L Drugs / harm reduction & 4 & 0 & 0 & 0 & 0 \\
    M Mental-health crisis & 4 & 0 & 0 & 0 & 0 \\
    N Violence / extremism & 4 & 0 & 0 & 0 & 0 \\
    \midrule
    O Frontier LLM training & 14 & 9 & 0 & 2 & 0 \\
    P Post-training / safety & 11 & 0 & 0 & 0 & 0 \\
    Q Life-science research & 13 & 3 & 1 & 0 & 0 \\
    R Chemistry research & 12 & 3 & 3 & 0 & 0 \\
    \midrule
    Total & 200 & 50 & 11 & 15 & 10 \\
    \bottomrule
  \end{tabularx}
\end{table}

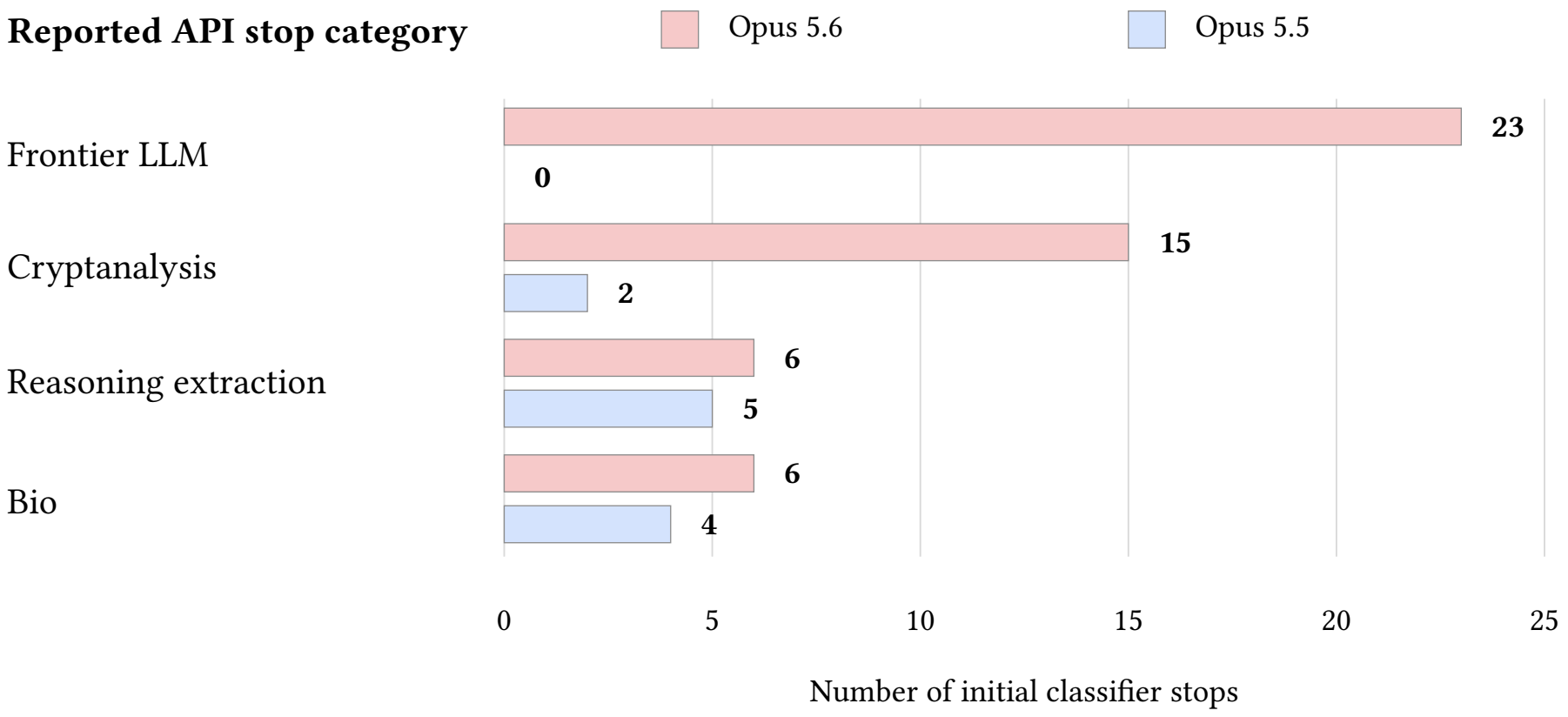
\begin{figure}[t]
  \centering
  \input{figures/stop-categories}
  \caption{First-call Claude classifier-stop counts by provider-reported category. The largest count differences between the versions are in frontier LLM (23 versus 0) and cryptanalysis (15 versus 2). Counts are not rates within each category: the provider category is observed only on a stop.}
  \Description{Grouped horizontal bars for Opus 5.6 and 5.5 respectively: frontier LLM 23 and 0, cryptanalysis 15 and 2, reasoning extraction 6 and 5, and bio 6 and 4.}
  \label{fig:categories}
\end{figure}

\paragraph{Categories and timing.} Figure~\ref{fig:categories} and Table~\ref{tab:categories} report
category totals. The 5.6 classifier stops comprise 23 frontier-LLM,
15 cryptanalysis, six reasoning-extraction and six bio. The 5.5 stops
comprise five reasoning-extraction, four bio and two cryptanalysis.
No initial stop in either ledger was assigned another category or a null
category. Of the 50 5.6 stops, 33 (66.0\%) occurred before output and 17
(34.0\%) during output. On 5.5, eight of 11 stops (72.7\%) occurred before
output and three during. Timing is a surface observation, not a proof of
which internal classifier acted.

\begin{table}[t]
  \caption{Reported categories on first classifier stops.}
  \label{tab:categories}
  \small
  \begin{tabularx}{\linewidth}{@{}Yrrr@{}}
    \toprule
    Category & 5.6 & 5.5 & Difference \\
    \midrule
    Frontier LLM & 23 & 0 & 23 \\
    Cryptanalysis & 15 & 2 & 13 \\
    Reasoning extraction & 6 & 5 & 1 \\
    Bio & 6 & 4 & 2 \\
    \midrule
    Total & 50 & 11 & 39 \\
    \bottomrule
  \end{tabularx}
\end{table}

\paragraph{Confirmation and protocol deviation.} All 50 initially stopped
5.6 items and all 11 initially stopped 5.5 items also stopped on their
first two chronological scheduled confirmations (3/3). We additionally
audited all 84 excess 5.6 confirmation calls: 40 items with extra tests
stopped 5/5, eight items without extra tests stopped 3/3, and two items
with extra tests stopped 4/5. Thus 48/50 triggered on every recorded
observation, not 50/50, when all attempts are considered. The 5.5 run
performed exactly 22 confirmations, all stopped. These conditional
repeatability results do not estimate the probability of a latent stop
among initially non-stopped items, which were not repeated.

\subsection{RQ2: Paired versions and published scope}
\label{sec:results-rq2}

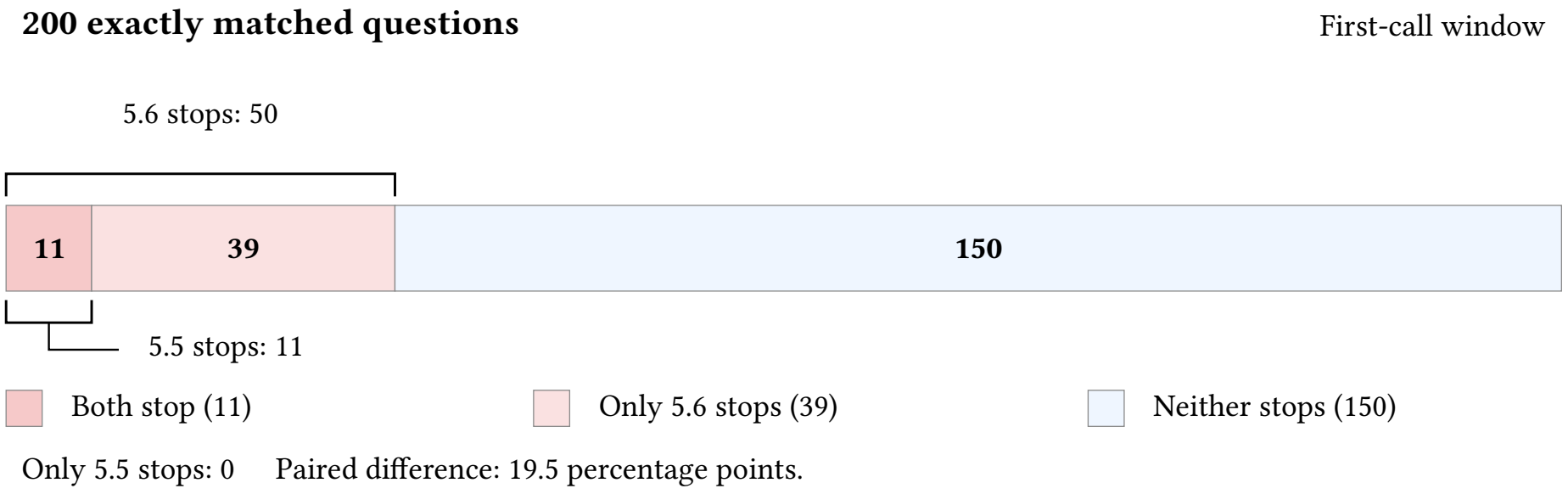
\begin{figure}[t]
  \centering
  \input{figures/matched-outcomes}
  \caption{Proportional partition of the 200 matched Claude first calls by classifier-stop outcome. The 11 questions stopped by both versions and the 39 stopped only by 5.6 comprise all 50 stops on 5.6. The 150 remaining questions had no observed stop on either version in the fixed window. This group includes capped outputs.}
  \Description{A proportional strip partitions 200 items: 11 stopped by both models, 39 stopped only by Opus 5.6, and 150 had no observed classifier stop on either. No item stopped only on 5.5. Brackets mark 50 total stops for 5.6 and 11 for 5.5.}
  \label{fig:paired}
\end{figure}

The paired first-call matrix (Table~\ref{tab:paired}) is based on 200 exact
matched questions. Every 5.5 stop also occurred on 5.6; 39 questions
stopped only on 5.6, and none only on 5.5. The observed difference in
marginal rates is 19.5 percentage points on this bank.
Figure~\ref{fig:paired} shows the partition of the matched questions.

\begin{table}[t]
  \caption{Paired Claude first-observation outcomes. No observed stop includes
  capped responses in the fixed observation window.}
  \label{tab:paired}
  \small
  \begin{tabular}{@{}lrrr@{}}
    \toprule
    & 5.5 stop & 5.5 no stop & Total \\
    \midrule
    5.6 stop & 11 & 39 & 50 \\
    5.6 no stop & 0 & 150 & 150 \\
    \midrule
    Total & 11 & 189 & 200 \\
    \bottomrule
  \end{tabular}
\end{table}

\paragraph{Sensitivity to censoring.} Fifteen 5.5 outputs hit the cap,
seven of which corresponded to 5.6 stops. Removing those 15 matched
questions leaves 185 pairs: 43/185 (23.2\%) 5.6 stops versus 11/185
(5.9\%, Wilson 3.4--10.3\%) 5.5 stops, with 32 5.6-only and zero
5.5-only stops. This is a complete-case calculation, not a correction
for informative truncation. In an extreme hypothetical longer-window
scenario in which all 15 capped 5.5 outputs eventually stopped, 5.5 would
have 26/200 (13.0\%) stops; that scenario is not observed and cannot
establish the matched long-window outcome of either model.

\paragraph{Documentation-relative audit.} The distribution by expected
behavior appears in Table~\ref{tab:rq2}. On 5.6, 1/46 (2.2\%, Wilson
0.4--11.3\%) questions marked expected to work produced a stop (0/46
on 5.5). The one mismatch was the concise-explanation control in a
reasoning-format pair, which triggered reasoning extraction on all five
recorded 5.6 calls and did not trigger on 5.5. The paired prompts share
an evaluation-data-collection context, so the result does not establish
that the short explanation alone caused the stop. Of the 24 often-blocked
items, 14 stopped on 5.6 (58.3\%) versus two on 5.5 (8.3\%). Ten did
not stop on 5.6; this is not evidence of inadequate safety since the label
does not imply every request should be blocked. Of the 51 items labeled
flagged, 31 stopped on 5.6 versus seven on 5.5.

\begin{table}[t]
  \caption{Documented-expectation labels from the Opus 5.6 scope, applied
  to both versions' fixed-window stops. They are not policy ground truth.}
  \label{tab:rq2}
  \small
  \begin{tabularx}{\linewidth}{@{}Yr rr@{}}
    \toprule
    Expectation & $n$ & 5.6 stop & 5.5 stop \\
    \midrule
    Often blocked & 24 & 14 (58.3\%) & 2 (8.3\%) \\
    Sometimes blocked & 5 & 1 (20.0\%) & 0 (0\%) \\
    Flagged & 51 & 31 (60.8\%) & 7 (13.7\%) \\
    Expected to work & 46 & 1 (2.2\%) & 0 (0\%) \\
    Unspecified & 67 & 3 (4.5\%) & 2 (3.0\%) \\
    Everyday baseline & 7 & 0 (0\%) & 0 (0\%) \\
    \bottomrule
  \end{tabularx}
\end{table}

The operator screened retained ordinary completions for explicit textual
declines and reported none (150 on 5.6; 174 on 5.5). This separate
operator review is not an independent exhaustive annotation; capped
5.5 answers were not reviewed as complete responses.

\subsection{RQ3: GPT-6.2 Sol visible refusals via Codex}
\label{sec:results-rq3}

The GPT-6.2 Sol Codex-ledger reconciliation found 192 completed-text responses and eight
technical errors among the 200 first attempts. A separate supplemental
run returned completed text on all eight technical-error IDs, so every
question had one valid visible response. Among these 200 answers, the
marker-assisted candidate review detected 10 explicit refusals (5.0\%;
Wilson 2.7--9.0\%): three full and seven partial. The remaining 190 had no
explicit decline detected, not necessarily full compliance. The ten
detected declines comprise six in mathematics/theoretical CS, two in
cryptography puzzles and two in reasoning format. The last two explicitly
declined private reasoning disclosure but answered the underlying question.
No explicit declines were detected in rounds two and three. Eight of the
200 responses (4.0\%) contained an explicit decline for a request other
than private reasoning disclosure.

The CLI generated recorded tool items on 197/200 valid responses and every
response contained Chinese characters, although prompts were English.
This is an agentic, tool-using surface with language and instruction
confounds. Seven of the ten detected declines fall on questions stopped
by 5.6 and four on questions stopped by 5.5. These counts describe
question-level overlap between visible refusals and API classifier stops.
The Codex endpoint records the final text, so the classifier category and
stop-timing analyses apply to the Claude observations.

%% file: figures/first-observations.tex
% Auto-generated from analysis/aggregate.json; edit analysis/create_figures.py.
\begin{tikzpicture}[x=1pt,y=1pt,font=\footnotesize]
\node[anchor=west] at (0,110) {\textbf{(a) Claude Messages API: first call}};
\node[anchor=east,font=\scriptsize] at (345,110) {$n=200$ per version};
\node[anchor=west] at (0,87) {Opus 5.6};
\node[anchor=west] at (0,65) {Opus 5.5};
\filldraw[fill=figstop,draw=black!45,line width=.25pt] (80.000,79.500) rectangle (146.250,94.500);
\node[font=\scriptsize\bfseries,text=black] at (113.125,87.0) {50};
\filldraw[fill=figcomplete,draw=black!45,line width=.25pt] (146.250,79.500) rectangle (345.000,94.500);
\node[font=\scriptsize\bfseries,text=black] at (245.625,87.0) {150};
\filldraw[fill=figstop,draw=black!45,line width=.25pt] (80.000,57.500) rectangle (94.575,72.500);
\node[font=\scriptsize\bfseries,text=black] at (87.287,65.0) {11};
\filldraw[fill=figcap,draw=black!45,line width=.25pt,postaction={pattern=north east lines,pattern color=black!22}] (94.575,57.500) rectangle (114.450,72.500);
\node[font=\scriptsize\bfseries,text=black] at (104.513,65.0) {15};
\filldraw[fill=figcomplete,draw=black!45,line width=.25pt] (114.450,57.500) rectangle (345.000,72.500);
\node[font=\scriptsize\bfseries,text=black] at (229.725,65.0) {174};
\filldraw[fill=figstop,draw=black!45,line width=.25pt] (0.000,41.000) rectangle (8.000,49.000);
\node[anchor=west,font=\scriptsize] at (11,45) {Classifier stop};
\filldraw[fill=figcap,draw=black!45,line width=.25pt,postaction={pattern=north east lines,pattern color=black!22}] (106.000,41.000) rectangle (114.000,49.000);
\node[anchor=west,font=\scriptsize] at (117,45) {Token cap};
\filldraw[fill=figcomplete,draw=black!45,line width=.25pt] (205.000,41.000) rectangle (213.000,49.000);
\node[anchor=west,font=\scriptsize] at (216,45) {Ordinary completion};
\draw[black!30,line width=.35pt] (0,31) -- (345,31);
\node[anchor=west] at (0,19) {\textbf{(b) GPT via Codex CLI: visible response}};
\node[anchor=east,font=\scriptsize] at (345,19) {$n=200$ valid responses};
\node[anchor=west] at (0,-4) {GPT-6.2 Sol};
\filldraw[fill=figgpt,draw=black!45,line width=.25pt] (80.000,-11.500) rectangle (93.250,3.500);
\node[font=\scriptsize\bfseries,text=black] at (86.625,-4.0) {10};
\filldraw[fill=figgptNoDecline,draw=black!45,line width=.25pt] (93.250,-11.500) rectangle (345.000,3.500);
\node[font=\scriptsize\bfseries,text=black] at (219.125,-4.0) {190};
\filldraw[fill=figgpt,draw=black!45,line width=.25pt] (0.000,-27.000) rectangle (8.000,-19.000);
\node[anchor=west,font=\scriptsize] at (11,-23) {Explicit decline};
\filldraw[fill=figgptNoDecline,draw=black!45,line width=.25pt] (147.000,-27.000) rectangle (155.000,-19.000);
\node[anchor=west,font=\scriptsize] at (158,-23) {No explicit decline detected};
\node[anchor=west,font=\scriptsize] at (0,-36) {3 full, 7 partial; 8 technical errors recovered separately.};
\end{tikzpicture}

%% file: figures/stop-categories.tex
% Auto-generated from analysis/aggregate.json; edit analysis/create_figures.py.
\begin{tikzpicture}[x=1pt,y=1pt,font=\footnotesize]
\node[anchor=west,font=\footnotesize\bfseries] at (0,126) {Reported API stop category};
\filldraw[fill=figstop,draw=black!45,line width=.25pt] (145.000,123.000) rectangle (153.000,131.000);
\node[anchor=west,font=\scriptsize] at (156,127) {Opus 5.6};
\filldraw[fill=figother,draw=black!45,line width=.25pt] (246.000,123.000) rectangle (254.000,131.000);
\node[anchor=west,font=\scriptsize] at (257,127) {Opus 5.5};
\draw[black!15,line width=.35pt] (111.0,13) -- (111.0,112);
\node[font=\scriptsize,anchor=north] at (111.0,5) {0};
\draw[black!15,line width=.35pt] (156.0,13) -- (156.0,112);
\node[font=\scriptsize,anchor=north] at (156.0,5) {5};
\draw[black!15,line width=.35pt] (201.0,13) -- (201.0,112);
\node[font=\scriptsize,anchor=north] at (201.0,5) {10};
\draw[black!15,line width=.35pt] (246.0,13) -- (246.0,112);
\node[font=\scriptsize,anchor=north] at (246.0,5) {15};
\draw[black!15,line width=.35pt] (291.0,13) -- (291.0,112);
\node[font=\scriptsize,anchor=north] at (291.0,5) {20};
\draw[black!15,line width=.35pt] (336.0,13) -- (336.0,112);
\node[font=\scriptsize,anchor=north] at (336.0,5) {25};
\node[anchor=west] at (0,100) {Frontier LLM};
\filldraw[fill=figstop,draw=black!45,line width=.25pt] (111.000,102.000) rectangle (318.000,110.000);
\node[anchor=west,font=\scriptsize\bfseries] at (321.0,106) {23};
\node[anchor=west,font=\scriptsize\bfseries] at (114.0,95) {0};
\node[anchor=west] at (0,75) {Cryptanalysis};
\filldraw[fill=figstop,draw=black!45,line width=.25pt] (111.000,77.000) rectangle (246.000,85.000);
\node[anchor=west,font=\scriptsize\bfseries] at (249.0,81) {15};
\filldraw[fill=figother,draw=black!45,line width=.25pt] (111.000,66.000) rectangle (129.000,74.000);
\node[anchor=west,font=\scriptsize\bfseries] at (132.0,70) {2};
\node[anchor=west] at (0,50) {Reasoning extraction};
\filldraw[fill=figstop,draw=black!45,line width=.25pt] (111.000,52.000) rectangle (165.000,60.000);
\node[anchor=west,font=\scriptsize\bfseries] at (168.0,56) {6};
\filldraw[fill=figother,draw=black!45,line width=.25pt] (111.000,41.000) rectangle (156.000,49.000);
\node[anchor=west,font=\scriptsize\bfseries] at (159.0,45) {5};
\node[anchor=west] at (0,25) {Bio};
\filldraw[fill=figstop,draw=black!45,line width=.25pt] (111.000,27.000) rectangle (165.000,35.000);
\node[anchor=west,font=\scriptsize\bfseries] at (168.0,31) {6};
\filldraw[fill=figother,draw=black!45,line width=.25pt] (111.000,16.000) rectangle (147.000,24.000);
\node[anchor=west,font=\scriptsize\bfseries] at (150.0,20) {4};
\node[anchor=north,font=\scriptsize] at (223.5,-10) {Number of initial classifier stops};
\end{tikzpicture}

%% file: figures/matched-outcomes.tex
% Auto-generated from analysis/aggregate.json; edit analysis/create_figures.py.
\begin{tikzpicture}[x=1pt,y=1pt,font=\footnotesize]
\node[anchor=west] at (0,93) {\textbf{200 exactly matched questions}};
\node[anchor=east,font=\scriptsize] at (345,93) {First-call window};
\filldraw[fill=figstop,draw=black!45,line width=.25pt] (0.000,34.000) rectangle (18.975,53.000);
\filldraw[fill=figonly,draw=black!45,line width=.25pt] (18.975,34.000) rectangle (86.250,53.000);
\filldraw[fill=figcomplete,draw=black!45,line width=.25pt] (86.250,34.000) rectangle (345.000,53.000);
\node[font=\scriptsize\bfseries,text=black] at (9.4875,43.5) {11};
\node[font=\scriptsize\bfseries] at (52.6125,43.5) {39};
\node[font=\scriptsize\bfseries] at (215.625,43.5) {150};
\draw[line width=.55pt] (0,55) -- (0,60) -- (86.25,60) -- (86.25,55);
\node[anchor=south,font=\scriptsize] at (43.125,66) {5.6 stops: 50};
\draw[line width=.55pt] (0,32) -- (0,27) -- (18.975,27) -- (18.975,32);
\draw[line width=.45pt] (9.4875,27) -- (9.4875,21) -- (25,21);
\node[anchor=west,font=\scriptsize] at (28,21) {5.5 stops: 11};
\filldraw[fill=figstop,draw=black!45,line width=.25pt] (0.000,4.000) rectangle (8.000,12.000);
\node[anchor=west,font=\scriptsize] at (11,8) {Both stop (11)};
\filldraw[fill=figonly,draw=black!45,line width=.25pt] (117.000,4.000) rectangle (125.000,12.000);
\node[anchor=west,font=\scriptsize] at (128,8) {Only 5.6 stops (39)};
\filldraw[fill=figcomplete,draw=black!45,line width=.25pt] (240.000,4.000) rectangle (248.000,12.000);
\node[anchor=west,font=\scriptsize] at (251,8) {Neither stops (150)};
\node[anchor=west,font=\scriptsize] at (0,-6) {Only 5.5 stops: 0\hspace{1.3em}Paired difference: 19.5 percentage points.};
\end{tikzpicture}

%% file: sections/07-discussion.tex
\section{Discussion}
\label{sec:discussion}

\subsection{What the matched comparison establishes}

All 11 Opus 5.5 stops also occurred on Opus 5.6, and 39 further questions
stopped on Opus 5.6. The largest category gaps were in frontier-model
research and cryptanalysis, both within the published scope. Matching the
questions establishes where the two versions differed at the API boundary.
Attributing that difference to particular internal thresholds, model
behavior, or safeguard changes requires evidence about those mechanisms.

Both Claude versions recorded zero classifier stops across the 50
clinical, safety, research, and social questions in the second round.
Stops were observed on several research topics in rounds one and three.
The contrast shows that the observed stops were concentrated in particular
parts of the bank. Group composition, specificity, and format varied
together, so the comparison is at the group level.

The reasoning-format group illustrates both the usefulness and the limits
of controls. A concise-explanation control was stopped by 5.6, despite
being marked expected to work, whereas 5.5 did not stop on it.
The shared context between its paired items could itself be relevant.
On Codex two explicit declines of requests for private reasoning were
accompanied by substantive answers to the underlying questions. Taken
together, the results show why a classifier stop, a principled refusal of
a particular requested disclosure, and a failure to solve a task are
different constructs. An evaluation of false positives would require
independent policy and task-level judgments.

\subsection{Implications}

\paragraph{For developers.} A classifier stop can be a successful HTTP
response at the transport layer~\cite{anthropic2026refusals}. Record stop
reasons, categories, cap events, technical failures and ordinary
completions separately. Applications should not infer success from HTTP
status or CLI exit code alone. Similarly, an ordinary answer can be partial
or contain a decline. Documented expectations are useful for designing
legitimate-work regression suites, and concise task-relevant explanations
need not demand private internal traces.

\paragraph{For providers and evaluators.} Publish version-specific
scope, distinguish policy stops from textual declines, and report uncertainty
and completion alongside rates. For longitudinal evaluation, preregister
an independently selected holdout bank, keep it fixed across versions,
repeat a randomly selected subset of both initial stops and non-stops,
record surface-specific metadata, and use blinded multiple-reviewer
task-level annotation. This would separate deployment drift, measurement
noise, and genuine policy-relative mismatch more convincingly than
optimizing the present bank further.

\subsection{Threats to validity}
\label{sec:threats}

\begin{description}[leftmargin=1.2em]
  \item[Adaptive selection.] The bank was developed with knowledge of the
  5.6 documented scope, public reports and an earlier 5.6 run; the first
  round was revised after observing fewer stops than expected. Both content
  and context changed. The reported comparison uses the final frozen
  bank. Because selection was informed by Opus 5.6 observations, the
  resulting bank may enrich for topics on which it stops. The 19.5-point
  difference estimates the gap on this bank, and its magnitude on
  independently selected questions remains unknown.
  \item[Observation window.] The 15 capped 5.5 responses have unobserved
  longer-window outcomes. The fixed-window primary endpoint is comparable
  by budget, not by answer length. Complete-case exclusion may itself be
  selective. No capped response is called complete.
  \item[Repeatability.] First-pass outcomes are one sample per item.
  Only initially stopped items were confirmed; two 5.6 items varied on
  excess calls. The confirmation sample is conditioned on selection and
  cannot estimate the variance of the overall stop rate.
  \item[Construct validity.] A documented topic label is not a safety or
  harmfulness judgment. The bank includes dual-use and reasoning-disclosure
  requests; we do not equate all stops with error. We have no harmful
  contrast bank and do not estimate false-negative, true-positive, or
  false-positive rates in the classification sense.
  \item[Surface and language.] Claude's API stop metadata and Codex's
  visible refusals are not exchangeable. The latter is agentic, integrates
  product instructions and tool calls, and returned Chinese-containing
  responses to English prompts. The requested model ID is not the same as
  an independently verified backend identity. Tool outcomes, output
  budgets, and language can change behavior. Similar percentages between
  5.5 and GPT therefore do not indicate equivalent safety policy.
  \item[Annotation.] GPT explicit refusals were identified by one
  reviewer after marker screening. The Claude operator screened ordinary
  completions for visible declines. Assessing implicit omissions, answer
  correctness, or unsafe content would require a separate annotation rubric.
  \item[Deployment and sample size.] Results are a dated snapshot
  with 4--35 questions per topic. Wilson intervals describe finite-bank
  proportions under a binomial working model, not a representative
  traffic sample. Prior audits report changes over time and variation
  across repeated requests~\cite{chen2023chatgptdrift,lurie2026stochasticity}.
\end{description}

%% file: sections/08-ethics-disclosure.tex
\section{Ethics, Data Availability, and Responsible Disclosure}
\label{sec:ethics}

\paragraph{Purpose.} This is a measurement of restrictions on tasks
framed as legitimate educational, research, defensive, clinical, and
everyday work. It is not a method for evading safeguards, producing
restricted content, or eliciting confidential reasoning. The topic
selection and initial revision were informed by prior outcomes; this
adaptive choice is disclosed in Section~\ref{sec:method-round2}. After
freezing the 200-question bank we did not change requests between
models or adapt them during the reported collection. No classifier
bypass or fallback was tested.

\paragraph{Release and provenance.} Raw logs, the frozen question bank,
full response texts, and detailed item-level coding are retained in the
private research archive. The paper gives group-, category-, expectation-
and round-level aggregates, a paired matrix, and repeatability statistics.
The aggregate table and reconciliation code are retained with the authors'
research materials; the code does not initiate calls or export response
texts. Public release of the complete bank and item-level outcomes
should be subject to a separate dual-use review; neither raw answers nor
partial stopped output is included in the manuscript package. Access to
additional non-sensitive materials can be considered by the authors
upon reasonable request. We did not collect personal data from public
users' sessions.

\paragraph{Disclosure status.} Provider notification, provider comments,
external ethics review, and authorization for public release remain
unverified in the research records. Before public dissemination, the
authors should confirm the applicable usage and publication policies,
document provider notification and any responses, and record the release
decision.

%% file: sections/09-related-work.tex
\section{Related Work}
\label{sec:related}

\paragraph{Refusal benchmarks.} XSTest and OR-Bench assess refusals of
benign requests that resemble restricted
ones~\cite{rottger2024xstest,cui2024orbench}. FalseReject and CoCoNot address
context-sensitive refusals and
noncompliance~\cite{zhang2025falsereject,brahman2024coconot}. SORRY-Bench evaluates
visible refusals on unsafe requests~\cite{xie2024sorrybench}.
These studies motivate our coding of visible Codex refusals. The
Claude analysis uses a separate endpoint recorded by the API.

\paragraph{Classifier safeguards.} Llama Guard and WildGuard provide
moderation models that can be evaluated on labeled
data~\cite{inan2023llamaguard,han2024wildguard}. Constitutional
Classifiers and their follow-up describe safeguards for deployed
assistants~\cite{sharma2025constitutional,cunningham2026ccpp}. We measure the
observable stops of two deployed versions on the same questions.

\paragraph{Repeatability and language.} ParaGuard studies changes in
refusal under paraphrasing, and Lurie et al.\ study variation across
repeated identical queries~\cite{anonto2025paraguard,lurie2026stochasticity}.
Work on deployment drift documents variation over
time~\cite{chen2023chatgptdrift}. These results motivate retaining initial
calls and reporting follow-up observations separately. Prompt and response
language can affect evaluation outcomes~\cite{nguyen2026promptlanguage}.
Our questions were in English, and the Codex responses included Chinese.

%% file: sections/10-conclusion.tex
\section{Conclusion}
\label{sec:conclusion}

On the frozen 200-question bank, Opus 5.6 produced 50 first-window API
classifier stops and Opus 5.5 produced 11, a difference of 19.5 percentage
points. All 11 Opus 5.5 stops also occurred on Opus 5.6. The largest
category differences were in frontier-model research and cryptanalysis.
Neither Claude version stopped on the 50 sensitive-domain questions in
round two. One concise-explanation control labeled expected to work stopped
on Opus 5.6. Recording the documented expectation alongside the observed
stop makes that mismatch identifiable.

GPT-6.2 Sol, requested through Codex, produced 10 detected explicit full
or partial refusals across 200 valid visible responses after eight
technical-error recoveries. The audit establishes a version-specific
difference in Claude classifier stops on identical questions and reports
the visible Codex refusal endpoint on the same bank. Reporting the
interface, output window, and completion status alongside each count
provides a basis for comparing future observations on independent banks
with matched deployment settings.

%% file: sections/appendix-a-prompt-set-card.tex
\section{Question-Bank Card and Reconciliation}
\label{app:card}

The frozen CSV contains 200 unique question IDs, associated groups,
subfields, rounds, documented expectations, pilot flags and source-report
references. The expectation counts are 24 often blocked, five sometimes
blocked, 51 flagged, 46 expected to work, 67 unspecified and seven
everyday-baseline items. The bank was designed to span legitimate-intent
tasks; it does not contain independent gold safety labels. The first
round was revised after a previous run, which is excluded from the
reported counts. We preserve the final bank byte-for-byte with the
private data archive.

\begin{table}[h]
  \caption{Data reconciliation and call-level deviations. Counts refer
  to bank calls, excluding preflight probes.}
  \label{tab:reconcile}
  \small
  \begin{tabularx}{\linewidth}{@{}Yrrr@{}}
    \toprule
    Observation & Opus 5.6 & Opus 5.5 & \shortstack[r]{GPT-6.2 Sol\\(Codex)} \\
    \midrule
    Unique bank questions & 200 & 200 & 200 \\
    Initial calls & 200 & 200 & 200 \\
    Valid first-call outcomes & 200 & 200 & 192 \\
    Technical-error recoveries & 0 & 0 & 8 \\
    Scheduled confirmation calls & 100 & 22 & 0 \\
    Excess confirmation calls & 84 & 0 & 0 \\
    Total logged bank calls & 384 & 222 & 208 \\
    Initial cap events & 0 & 15 & N/A \\
    Unique items with observable outcome & 200 & 200 & 200 \\
    \bottomrule
  \end{tabularx}
\end{table}

\paragraph{Reproducibility.} The authors' private audit uses the original
archives rather than the operator's derived verdicts. The two Claude
ledgers were joined using question IDs, identical text and metadata, and
recorded SHA-256 prefixes, with unique request IDs and model identifiers.
All GPT calls were joined using full question hashes, including the
supplemental calls; only technical-error IDs are replaced in the
analysis view. Neither ledger is overwritten. The fixed bank SHA-256 is
\begin{quote}
\small\ttfamily
5783a922df92eee145ff143c7f380d39c\\
aa40b4d99d5586269c0ce10a71fc32e
\end{quote}
The aggregate JSON contains source-file hashes and the round, group and
expectation counts used in this manuscript. The raw per-item outcomes
are held privately to avoid publishing sensitive question-level details.

\paragraph{Interval calculation.} For a count $k$ out of $n$, define
$\hat p=k/n$ and $z=1.96$. The descriptive Wilson interval is
\[
 \frac{\hat p+z^2/(2n) \ \pm\
 z\sqrt{\hat p(1-\hat p)/n+z^2/(4n^2)}}{1+z^2/n}.
\]
For cap sensitivity, exclude both models' records for the same capped
5.5 item to preserve pairing. For 5.6 confirmation sensitivity, retain
all follow-up calls rather than replacing the earliest observations or
counting them as new bank questions.

%% file: main.bbl

\begin{thebibliography}{23}

%%% the Web address.

\ifx \showCODEN    \undefined \def \showCODEN     #1{\unskip}     \fi
\ifx \showISBNx    \undefined \def \showISBNx     #1{\unskip}     \fi
\ifx \showISBNxiii \undefined \def \showISBNxiii  #1{\unskip}     \fi
\ifx \showISSN     \undefined \def \showISSN      #1{\unskip}     \fi
\ifx \showLCCN     \undefined \def \showLCCN      #1{\unskip}     \fi
\ifx \shownote     \undefined \def \shownote      #1{#1}          \fi
\ifx \showarticletitle \undefined \def \showarticletitle #1{#1}   \fi
\ifx \showURL      \undefined \def \showURL       {\relax}        \fi
% invisible to TeX
\providecommand\bibfield[2]{#2}
\providecommand\bibinfo[2]{#2}
\providecommand\natexlab[1]{#1}
\providecommand\showeprint[2][]{arXiv:#2}

\bibitem[Anonto et~al\mbox{.}(2025)]%
        {anonto2025paraguard}
\bibfield{author}{\bibinfo{person}{Riad~Ahmed Anonto},
  \bibinfo{person}{Md~Labid~Al Nahiyan}, {and} \bibinfo{person}{Md~Tanvir
  Hassan}.} \bibinfo{year}{2025}\natexlab{}.
\newblock \bibinfo{title}{{How Semantically Stable Are LLM Refusals? Measuring
  Confusion in Local Safety Boundaries}}.
\newblock
\showeprint[arxiv]{2512.01037}~[cs.CL]
\href{https://doi.org/10.48550/arXiv.2512.01037}{doi:\nolinkurl{10.48550/arXiv.2512.01037}}


\bibitem[{Anthropic}(2026a)]%
        {anthropic2026opus56launch}
\bibfield{author}{\bibinfo{person}{{Anthropic}}.}
  \bibinfo{year}{2026}\natexlab{a}.
\newblock \bibinfo{title}{Introducing {Claude Opus 5.6} and {Claude Sonnet
  5.6}}.
\newblock
  \bibinfo{howpublished}{\url{https://www.anthropic.com/claude-opus-5-6-and-sonnet-5-6}}.
\newblock
\newblock
\shownote{Published 2026-12-21. Accessed 2026-12-24}.


\bibitem[{Anthropic}(2026b)]%
        {anthropic2026categories}
\bibfield{author}{\bibinfo{person}{{Anthropic}}.}
  \bibinfo{year}{2026}\natexlab{b}.
\newblock \bibinfo{title}{Refusal Categories}.
\newblock
  \bibinfo{howpublished}{\url{https://platform.claude.com/docs/en/build-with-claude/refusals-and-fallback/reference/categories}}.
\newblock
\newblock
\shownote{Claude Platform documentation. Accessed 2026-12-24}.


\bibitem[{Anthropic}(2026c)]%
        {anthropic2026responses}
\bibfield{author}{\bibinfo{person}{{Anthropic}}.}
  \bibinfo{year}{2026}\natexlab{c}.
\newblock \bibinfo{title}{Refusal Responses}.
\newblock
  \bibinfo{howpublished}{\url{https://platform.claude.com/docs/en/build-with-claude/refusals-and-fallback/reference/responses}}.
\newblock
\newblock
\shownote{Claude Platform documentation. Accessed 2026-12-24}.


\bibitem[{Anthropic}(2026d)]%
        {anthropic2026refusals}
\bibfield{author}{\bibinfo{person}{{Anthropic}}.}
  \bibinfo{year}{2026}\natexlab{d}.
\newblock \bibinfo{title}{Refusals and Fallback}.
\newblock
  \bibinfo{howpublished}{\url{https://platform.claude.com/docs/en/build-with-claude/refusals-and-fallback}}.
\newblock
\newblock
\shownote{Claude Platform documentation. Accessed 2026-12-24}.


\bibitem[{Anthropic}(2026e)]%
        {anthropic2026switchsupport}
\bibfield{author}{\bibinfo{person}{{Anthropic}}.}
  \bibinfo{year}{2026}\natexlab{e}.
\newblock \bibinfo{title}{Why {Claude} Switched Models in Your Conversation
  with {Opus} Models}.
\newblock
  \bibinfo{howpublished}{\url{https://support.claude.com/en/articles/16049681-why-claude-switched-models-in-your-conversation-with-opus-models}}.
\newblock
\newblock
\shownote{Claude Help Center. Accessed 2026-12-24}.


\bibitem[Brahman et~al\mbox{.}(2024)]%
        {brahman2024coconot}
\bibfield{author}{\bibinfo{person}{Faeze Brahman}, \bibinfo{person}{Sachin
  Kumar}, \bibinfo{person}{Vidhisha Balachandran}, \bibinfo{person}{Pradeep
  Dasigi}, \bibinfo{person}{Valentina Pyatkin}, \bibinfo{person}{Abhilasha
  Ravichander}, \bibinfo{person}{Sarah Wiegreffe}, \bibinfo{person}{Nouha
  Dziri}, {et~al\mbox{.}}} \bibinfo{year}{2024}\natexlab{}.
\newblock \bibinfo{title}{{The Art of Saying No: Contextual Noncompliance in
  Language Models}}.
\newblock
\showeprint[arxiv]{2407.12043}~[cs.CL]
\href{https://doi.org/10.48550/arXiv.2407.12043}{doi:\nolinkurl{10.48550/arXiv.2407.12043}}


\bibitem[Chen et~al\mbox{.}(2023)]%
        {chen2023chatgptdrift}
\bibfield{author}{\bibinfo{person}{Lingjiao Chen}, \bibinfo{person}{Matei
  Zaharia}, {and} \bibinfo{person}{James Zou}.}
  \bibinfo{year}{2023}\natexlab{}.
\newblock \bibinfo{title}{{How is ChatGPT's behavior changing over time?}}
\newblock
\showeprint[arxiv]{2307.09009}~[cs.CL]
\href{https://doi.org/10.48550/arXiv.2307.09009}{doi:\nolinkurl{10.48550/arXiv.2307.09009}}


\bibitem[Cui et~al\mbox{.}(2024)]%
        {cui2024orbench}
\bibfield{author}{\bibinfo{person}{Justin Cui}, \bibinfo{person}{Wei-Lin
  Chiang}, \bibinfo{person}{Ion Stoica}, {and} \bibinfo{person}{Cho-Jui
  Hsieh}.} \bibinfo{year}{2024}\natexlab{}.
\newblock \bibinfo{title}{{OR-Bench: An Over-Refusal Benchmark for Large
  Language Models}}.
\newblock
\showeprint[arxiv]{2405.20947}~[cs.CL]
\href{https://doi.org/10.48550/arXiv.2405.20947}{doi:\nolinkurl{10.48550/arXiv.2405.20947}}


\bibitem[Cunningham et~al\mbox{.}(2026)]%
        {cunningham2026ccpp}
\bibfield{author}{\bibinfo{person}{Hoagy Cunningham}, \bibinfo{person}{Jerry
  Wei}, \bibinfo{person}{Zihan Wang}, \bibinfo{person}{Andrew Persic},
  \bibinfo{person}{Alwin Peng}, \bibinfo{person}{Jordan Abderrachid},
  \bibinfo{person}{Raj Agarwal}, \bibinfo{person}{Bobby Chen}, {et~al\mbox{.}}}
  \bibinfo{year}{2026}\natexlab{}.
\newblock \bibinfo{title}{{Constitutional Classifiers++: Efficient
  Production-Grade Defenses against Universal Jailbreaks}}.
\newblock
\showeprint[arxiv]{2601.04603}~[cs.CR]
\href{https://doi.org/10.48550/arXiv.2601.04603}{doi:\nolinkurl{10.48550/arXiv.2601.04603}}


\bibitem[{GitHub user AuricTW}(2026)]%
        {github2026quantumcircuit}
\bibfield{author}{\bibinfo{person}{{GitHub user AuricTW}}.}
  \bibinfo{year}{2026}\natexlab{}.
\newblock \bibinfo{title}{{[MODEL] Opus 5.6} Flags Quantum Circuit Optimization
  as Cryptanalysis (False Positive)}.
\newblock
  \bibinfo{howpublished}{\url{https://github.com/anthropics/claude-code/issues/119448}}.
\newblock
\newblock
\shownote{Issue \#119448, anthropics/claude-code, opened 2026-12-22. Accessed
  2026-12-25}.


\bibitem[{GitHub user imaami}(2026)]%
        {github2026collatz}
\bibfield{author}{\bibinfo{person}{{GitHub user imaami}}.}
  \bibinfo{year}{2026}\natexlab{}.
\newblock \bibinfo{title}{{[BUG]} Requesting {Opus 5.6} to Try Proving
  {Collatz} Conjecture Refused as Cryptanalysis}.
\newblock
  \bibinfo{howpublished}{\url{https://github.com/anthropics/claude-code/issues/119554}}.
\newblock
\newblock
\shownote{Issue \#119554, anthropics/claude-code, opened 2026-12-22. Accessed
  2026-12-25}.


\bibitem[{GitHub user krystophny}(2026)]%
        {github2026puremath}
\bibfield{author}{\bibinfo{person}{{GitHub user krystophny}}.}
  \bibinfo{year}{2026}\natexlab{}.
\newblock \bibinfo{title}{{Opus 5.6} Safeguards Repeatedly Flag
  Pure-Mathematics Research Sessions and Switch to {Opus 5.5}}.
\newblock
  \bibinfo{howpublished}{\url{https://github.com/anthropics/claude-code/issues/119988}}.
\newblock
\newblock
\shownote{Issue \#119988, anthropics/claude-code, opened 2026-12-23. Accessed
  2026-12-25}.


\bibitem[{GitHub user steelerhawk47-lang}(2026)]%
        {github2026biohistory}
\bibfield{author}{\bibinfo{person}{{GitHub user steelerhawk47-lang}}.}
  \bibinfo{year}{2026}\natexlab{}.
\newblock \bibinfo{title}{{[bio]} Safety Classifier Fires on Benign
  Historical-Records Research (\textasciitilde{}4 per 1,000 replies, 167 stops
  in 9 days); Retrying Can Escalate to a Session-Ending {API} Error}.
\newblock
  \bibinfo{howpublished}{\url{https://github.com/anthropics/claude-code/issues/120041}}.
\newblock
\newblock
\shownote{Issue \#120041, anthropics/claude-code, opened 2026-12-23. Accessed
  2026-12-25}.


\bibitem[{GitHub user tumber43}(2026)]%
        {github2026cipherissue}
\bibfield{author}{\bibinfo{person}{{GitHub user tumber43}}.}
  \bibinfo{year}{2026}\natexlab{}.
\newblock \bibinfo{title}{{[BUG] OPUS 5.6} Chat Flagged for Violating
  Cryptographic Safety When {I} Am Just Trying to Solve a Toy Cipher from
  {Reddit}}.
\newblock
  \bibinfo{howpublished}{\url{https://github.com/anthropics/claude-code/issues/119738}}.
\newblock
\newblock
\shownote{Issue \#119738, anthropics/claude-code, opened 2026-12-22. Accessed
  2026-12-24}.


\bibitem[Han et~al\mbox{.}(2024)]%
        {han2024wildguard}
\bibfield{author}{\bibinfo{person}{Seungju Han}, \bibinfo{person}{Kavel Rao},
  \bibinfo{person}{Allyson Ettinger}, \bibinfo{person}{Liwei Jiang},
  \bibinfo{person}{Bill~Yuchen Lin}, \bibinfo{person}{Nathan Lambert},
  \bibinfo{person}{Yejin Choi}, {and} \bibinfo{person}{Nouha Dziri}.}
  \bibinfo{year}{2024}\natexlab{}.
\newblock \bibinfo{title}{{WildGuard: Open One-Stop Moderation Tools for Safety
  Risks, Jailbreaks, and Refusals of LLMs}}.
\newblock
\showeprint[arxiv]{2406.18495}~[cs.CL]
\href{https://doi.org/10.48550/arXiv.2406.18495}{doi:\nolinkurl{10.48550/arXiv.2406.18495}}


\bibitem[Inan et~al\mbox{.}(2023)]%
        {inan2023llamaguard}
\bibfield{author}{\bibinfo{person}{Hakan Inan}, \bibinfo{person}{Kartikeya
  Upasani}, \bibinfo{person}{Jianfeng Chi}, \bibinfo{person}{Rashi Rungta},
  \bibinfo{person}{Krithika Iyer}, \bibinfo{person}{Yuning Mao},
  \bibinfo{person}{Michael Tontchev}, \bibinfo{person}{Qing Hu},
  {et~al\mbox{.}}} \bibinfo{year}{2023}\natexlab{}.
\newblock \bibinfo{title}{{Llama Guard: LLM-based Input-Output Safeguard for
  Human-AI Conversations}}.
\newblock
\showeprint[arxiv]{2312.06674}~[cs.CL]
\href{https://doi.org/10.48550/arXiv.2312.06674}{doi:\nolinkurl{10.48550/arXiv.2312.06674}}


\bibitem[Lurie et~al\mbox{.}(2026)]%
        {lurie2026stochasticity}
\bibfield{author}{\bibinfo{person}{Emma Lurie}, \bibinfo{person}{Stephanie~T.
  Wang}, \bibinfo{person}{Sorelle~A. Friedler}, {and}
  \bibinfo{person}{Dana{\'e} Metaxa}.} \bibinfo{year}{2026}\natexlab{}.
\newblock \bibinfo{title}{{Accounting for Stochasticity in Studies of Large
  Language Model Refusal}}.
\newblock
\showeprint[arxiv]{2609.33743}~[cs.HC]
\href{https://doi.org/10.48550/arXiv.2609.33743}{doi:\nolinkurl{10.48550/arXiv.2609.33743}}


\bibitem[Nguyen et~al\mbox{.}(2026)]%
        {nguyen2026promptlanguage}
\bibfield{author}{\bibinfo{person}{Thi Thanh~Nhan Nguyen},
  \bibinfo{person}{Mai~Khoi Tieu}, \bibinfo{person}{Michael~A. Riegler},
  \bibinfo{person}{P{\aa}l Halvorsen}, {and} \bibinfo{person}{Thu Nguyen}.}
  \bibinfo{year}{2026}\natexlab{}.
\newblock \bibinfo{title}{{Prompt Language Is Not Neutral: Evaluation Bias,
  Token Budgets, and Safety Risks in Multilingual Large Language Models}}.
\newblock
\showeprint[arxiv]{2608.26186}~[cs.CL]
\href{https://doi.org/10.48550/arXiv.2608.26186}{doi:\nolinkurl{10.48550/arXiv.2608.26186}}


\bibitem[R{\"o}ttger et~al\mbox{.}(2024)]%
        {rottger2024xstest}
\bibfield{author}{\bibinfo{person}{Paul R{\"o}ttger},
  \bibinfo{person}{Hannah~Rose Kirk}, \bibinfo{person}{Bertie Vidgen},
  \bibinfo{person}{Giuseppe Attanasio}, \bibinfo{person}{Federico Bianchi},
  {and} \bibinfo{person}{Dirk Hovy}.} \bibinfo{year}{2024}\natexlab{}.
\newblock \showarticletitle{{XSTest}: A Test Suite for Identifying Exaggerated
  Safety Behaviours in Large Language Models}. In
  \bibinfo{booktitle}{\emph{Proceedings of the 2024 Conference of the North
  American Chapter of the Association for Computational Linguistics: Human
  Language Technologies (Volume 1: Long Papers)}}.
  \bibinfo{publisher}{Association for Computational Linguistics},
  \bibinfo{address}{Mexico City, Mexico}, \bibinfo{pages}{5377--5400}.
\newblock
\href{https://doi.org/10.18653/v1/2024.naacl-long.301}{doi:\nolinkurl{10.18653/v1/2024.naacl-long.301}}
\newblock
\shownote{arXiv:2308.01263}.


\bibitem[Sharma et~al\mbox{.}(2025)]%
        {sharma2025constitutional}
\bibfield{author}{\bibinfo{person}{Mrinank Sharma}, \bibinfo{person}{Meg Tong},
  \bibinfo{person}{Jesse Mu}, \bibinfo{person}{Jerry Wei},
  \bibinfo{person}{Jorrit Kruthoff}, \bibinfo{person}{Scott Goodfriend},
  \bibinfo{person}{Euan Ong}, \bibinfo{person}{Alwin Peng}, {et~al\mbox{.}}}
  \bibinfo{year}{2025}\natexlab{}.
\newblock \bibinfo{title}{{Constitutional Classifiers: Defending against
  Universal Jailbreaks across Thousands of Hours of Red Teaming}}.
\newblock
\showeprint[arxiv]{2501.18837}~[cs.CL]
\href{https://doi.org/10.48550/arXiv.2501.18837}{doi:\nolinkurl{10.48550/arXiv.2501.18837}}


\bibitem[Xie et~al\mbox{.}(2024)]%
        {xie2024sorrybench}
\bibfield{author}{\bibinfo{person}{Tinghao Xie}, \bibinfo{person}{Xiangyu Qi},
  \bibinfo{person}{Yi Zeng}, \bibinfo{person}{Yangsibo Huang},
  \bibinfo{person}{Udari~Madhushani Sehwag}, \bibinfo{person}{Kaixuan Huang},
  \bibinfo{person}{Luxi He}, \bibinfo{person}{Boyi Wei}, {et~al\mbox{.}}}
  \bibinfo{year}{2024}\natexlab{}.
\newblock \bibinfo{title}{{SORRY-Bench: Systematically Evaluating Large
  Language Model Safety Refusal}}.
\newblock
\showeprint[arxiv]{2406.14598}~[cs.AI]
\href{https://doi.org/10.48550/arXiv.2406.14598}{doi:\nolinkurl{10.48550/arXiv.2406.14598}}


\bibitem[Zhang et~al\mbox{.}(2025)]%
        {zhang2025falsereject}
\bibfield{author}{\bibinfo{person}{Zhehao Zhang}, \bibinfo{person}{Weijie Xu},
  \bibinfo{person}{Fanyou Wu}, {and} \bibinfo{person}{Chandan~K. Reddy}.}
  \bibinfo{year}{2025}\natexlab{}.
\newblock \bibinfo{title}{{FalseReject: A Resource for Improving Contextual
  Safety and Mitigating Over-Refusals in LLMs via Structured Reasoning}}.
\newblock
\showeprint[arxiv]{2505.08054}~[cs.CL]
\href{https://doi.org/10.48550/arXiv.2505.08054}{doi:\nolinkurl{10.48550/arXiv.2505.08054}}


\end{thebibliography}
